\documentclass[journal=eds]{CUP-JNL-DTM}%

\usepackage{graphicx}
\usepackage{multirow}
\usepackage{amsmath,amssymb,amsfonts}
\usepackage{mathrsfs}
\usepackage{appendix}
\usepackage[T1]{fontenc}
\usepackage{newtxtext}
\usepackage{newtxmath}
\usepackage{textcomp}
\usepackage{xcolor}
\usepackage[colorlinks,allcolors=blue]{hyperref}

\numberwithin{equation}{section}

\makeatletter
\def\ps@titlepage{\let\@oddhead\@empty\let\@evenhead\@empty}
\def\ArtType{}
\makeatother
\begin{document}

\begin{Frontmatter}

\title[Learning optimal drifter release locations]{Learning Optimal Drifter Release Locations for Surface Current Estimation in the Levantine Mediterranean}

\author[1,3]{Anis Hammoud}
\author[2]{Julien Brajard}
\author*[3]{Leila Issa}

\authormark{Hammoud \textit{et al}.}

\address[1]{\orgdiv{Computational Science Department}, \orgname{American University of Beirut}, \orgaddress{\city{Beirut}, \country{Lebanon}}}

\address[2]{\orgname{Nansen Environmental and Remote Sensing Center}, \orgaddress{\city{Bergen}, \country{Norway}}}

\address[3]{\orgdiv{Department of Computer Science and Mathematics}, \orgname{Lebanese American University}, \orgaddress{\city{Beirut}, \country{Lebanon}}. \email{leila.issa@lau.edu.lb}}


\abstract{Satellite-derived ocean currents provide valuable estimates of surface circulation, but they are affected by measurement errors, especially near coastal regions, and often do not resolve smaller-scale dynamics. Lagrangian drifter trajectories can help correct these altimetry velocity fields through data assimilation. The success of assimilation strongly depends on the placement of drifters. In this work, we propose a deep-learning framework for identifying favorable drifter release locations in the Levantine Mediterranean. Using synthetic drifter trajectories generated from an ocean reanalysis and assimilated into a satellite-derived field, we compute spatial maps of the improvement in velocity reconstruction associated with different release locations. These maps are then used to train an ensemble of U-Net convolutional neural networks (CNNs) to predict favorable release regions from the first day of the background and reference velocity fields. We evaluate the suggested locations against a deployment strategy based on the unstable manifolds of the flow, considering both random releases within selected regions and single deterministic releases. 
We evaluated the deployment strategies in one region
and assessed geographical generalization in a second
region without retraining the CNN.
In the first region, the CNN-guided random release
achieved a normalized efficiency of 71.64\%,
compared with 39.55\% for the manifold-based strategy.
The CNN-guided strategy also outperformed the baseline
in the second region.
These results demonstrate the promise of the proposed
framework for guiding drifter deployments and provide
a basis for further development toward operational use.}

\end{Frontmatter}

\section*{Impact Statement}
{Drifters are a valuable but limited resource for observing ocean surface currents, and where they are released strongly affects how much they improve the current estimates derived from satellites. This study shows that a deep-learning model, trained on simulated assimilation experiments, can predict from the ocean state at the time of deployment which release locations will most improve satellite-derived surface currents in the eastern Mediterranean. The model-selected locations consistently outperformed a widely used physics-based strategy, including in a region not used for training, and are obtained almost instantly once the model is trained. The approach could help plan drifter campaigns supporting pollution tracking, oil-spill response, and search and rescue.}

\section{Introduction}


The accurate knowledge of ocean velocity fields is essential for
understanding and predicting ocean transport. This knowledge is
important for a wide range of environmental and operational
applications, including pollution tracking, oil spill mitigation,
search and rescue operations, and marine ecosystem management.
However, accurately estimating ocean circulation remains
challenging because of the nonlinear and multiscale nature of
ocean dynamics, uncertainties in numerical models and external
forcing, and the limited spatial and temporal coverage of
observations \citep{wunsch2007practical,challenges}. These
limitations affect the reconstruction of ocean velocity fields,
particularly where sparse observations and unresolved small scale
dynamics constrain the accuracy of circulation estimates.

Ocean velocity fields are commonly estimated using numerical
models and satellite observations. Satellite altimetry, in
particular, provides estimates of geostrophic surface currents
from sea surface height measurements and has substantially
improved the characterization of mesoscale circulation
\citep{taburet2019duacs}. Nevertheless, altimetry derived
currents remain subject to measurement and mapping errors
and have limited ability to resolve smaller-scale dynamics,
particularly in coastal regions
\citep{carret2023assessing,ciani2025estimating}.
Lagrangian observations from surface drifters provide
complementary information about ocean transport and can
be assimilated to improve Eulerian velocity estimates
\citep{KAMACHI1995159,nilsson2012variational,BAAKLINI2021101850,bertin2024fusion}. 

Data assimilation combines observations with background estimates,
often obtained from numerical models, to improve estimates of
the ocean state \citep{wunsch2007practical}. The effectiveness
of Lagrangian data assimilation depends on the quality,
number, and spatial distribution of drifter observations,
as well as the flow regions sampled by their trajectories
\citep{hernandez1995optimizing,toner2001reconstructing,
nilsson2012variational}. Since drifter deployment and
maintenance require substantial resources, the number of
available observations is generally limited. Selecting
effective release locations is therefore an important
aspect of observing-system design. The central question
is where to deploy a limited number of drifters to
maximize the improvement in velocity reconstruction
achieved through assimilation.

Early studies investigated drifter deployment using criteria
based on spatial coverage and the dynamical structure of
the flow. For example, \citet{hernandez1995optimizing}
used a genetic algorithm to optimize release locations
based on trajectory coverage. Researchers then explored
deployment strategies guided by Lagrangian transport
geometry, particularly the stable and unstable manifolds
associated with hyperbolic flow structures. Trajectories
released near unstable manifolds can separate rapidly
and sample a wider region of the flow. Using a spectral
reconstruction approach, \citet{poje2002drifter} showed
that manifold guided deployments reduce velocity
reconstruction errors compared with random releases.
Similarly, \citet{molcard2006directed} demonstrated
improved reconstruction using directed deployments
within an optimal interpolation assimilation framework.
Although these strategies can improve spatial sampling,
trajectory dispersion and coverage are indirect measures
of the information gained through assimilation.
Locations that promote extensive sampling do not
necessarily yield the greatest reduction in reconstruction
error. Identifying locations that maximize this reduction
by direct numerical evaluation requires testing many
candidate deployments, each involving trajectory
integration and data assimilation, which can become
computationally expensive.

Recent advances in deep learning offer new opportunities
to approximate complex nonlinear relationships with low
computational cost once a model has been trained.
In oceanography, deep learning has been applied to
trajectory prediction \citep{song2024developing},
the representation of unresolved dynamics
\citep{aksamit2020machine,brajard2021combining},
and ocean state reconstruction through learned
data assimilation approaches
\citep{fablet2021learning,beauchamp20234dvarnet,
zavala2025convolutional}. Other studies have investigated
the reconstruction of surface currents from satellite
observations \citep{ciani2025estimating} and the
inference of ocean flow from Lagrangian trajectories
\citep{champenois2026predicting}. These developments
motivate the use of deep learning to support drifter
deployment decisions. In particular, a neural network
trained on assimilation outcomes could learn the
relationship between release locations and the resulting
improvement in velocity reconstruction, reducing the
need for repeated assimilation experiments when
evaluating candidate deployments. This provides a
basis for identifying drifter release locations that
maximize the reduction in reconstruction error
obtained from data assimilation. 

In this work, we propose a deep-learning framework for the identification of favorable
drifter release locations in the Levantine Mediterranean Sea. Following the
Lagrangian data assimilation approach of \citet{issa2016modelling}, we generate
a database of synthetic assimilation experiments to quantify the reduction
in velocity reconstruction error associated with different drifter release
locations. These experiments are then used to train an ensemble of convolutional neural
networks to predict the spatial distribution of the expected assimilation
improvement from the initial ocean state. We evaluate the proposed approach by comparing its performance
with a physics-based deployment strategy relying on the unstable manifolds
of the flow. Our results show that the proposed framework identifies
regions that yield greater assimilation improvements than the
unstable-manifold-based strategy, including in a geographically distinct
region not used for training. The present study aims to demonstrate the potential of the proposed framework under idealized conditions, as a first step toward its operational application.

This manuscript is organized as follows. Section~\ref{data_method} introduces the datasets and describes the proposed methodology, including the generation of the training dataset, the data assimilation procedure, the bagged U-Net model, and the experimental setup. Section~\ref{results} presents the results, Section~\ref{discussion} discusses the performance and limitations of the proposed approach, and Section~\ref{conclusion} summarizes the main findings.

\section{Data and methods}\label{data_method}
We adapt and train a Convolutional Neural Network (CNN) based on the U-Net architecture \citep{ronneberger2015u} to predict favorable drifter release locations in the Levantine Mediterranean Sea, using the first day of the background and truth velocity fields.

{To define favorable release locations, we use synthetic drifter assimilation experiments in which the background velocity field is corrected using the assimilation algorithm of {\citet{issa2016modelling}}. For each hypothetical drifter release location, we quantify the improvement of the assimilated flow relative to the background flow and use this improvement to construct a spatial gain map. Locations associated with larger gains are therefore considered more favorable for drifter deployment. In these experiments, the altimeter product provides the background velocity field, while the reanalysis is referred to as the truth field. The assimilation framework along with the construction of the gain maps are presented in Section~\ref{sec:gain_map}.
We train the CNN using these gain maps as target outputs, while providing only the first day of the background and truth velocity fields as inputs. The trained model therefore infers the spatial distribution of assimilation gain from information available at the beginning of the deployment period. We evaluate the resulting predictions  by comparing the CNN-guided release locations with a physics based deployment strategy based on the unstable manifold computed from the first day of the truth velocity field {\citep{molcard2006directed}}. }

\subsection{Background and reference ocean velocity data}
\begin{figure}[htbp]
    \centering
    \includegraphics[width=\linewidth]{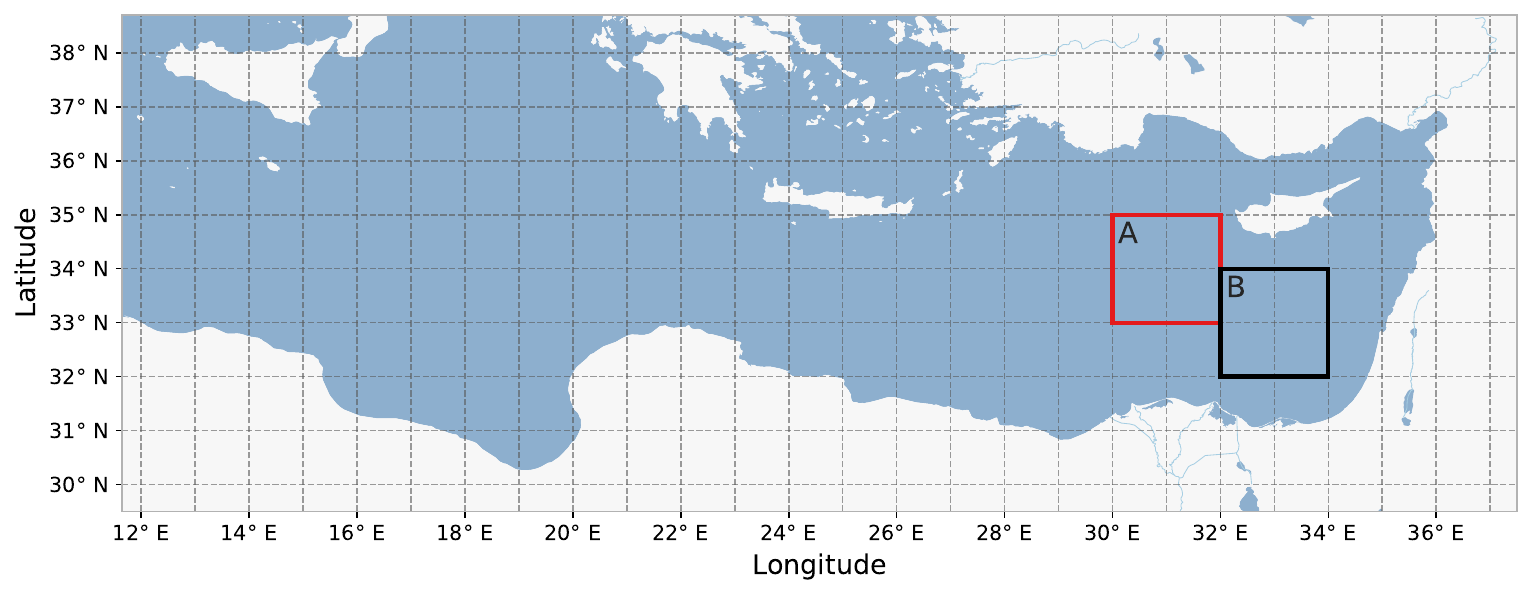}
    \caption{Figure showing both regions A and B. Region A (red box) is the region where all training, validation, and test samples are generated. Region B (black box) is the new region.}
    \label{fig:regionb_map}
\end{figure}

The study is performed in two different regions of the Levantine Mediterranean (see Figure~\ref{fig:regionb_map}). Region A is where the model is trained and calibrated. Some retained samples from the same region A serve as a testing set where we evaluate the performance of our trained model. Region B is where we assess the generalization ability of the trained network. The velocity fields are provided by the Copernicus Marine Service. The satellite altimetry product \citep{CMEMS_altimetry} is
considered as the background field to be corrected, while the Mediterranean Sea physics reanalysis \citep{CMEMS_reanalysis} is used as the reference field. In practice, the true state of the ocean is numerically unknown. We note that the reanalysis field is defined on a grid much finer than the altimetry field. Thus, the reanalysis is linearly interpolated on the uniform coarse grid of altimetry so that both fields are defined on the same uniform grid with $\Delta \text{lon}=\Delta \text{lat}=0.125^{\circ}$. Daily snapshots of both fields span approximately 32 years, namely, between January 1993 and July 2025.
 
\subsection{Data assimilation framework and construction of the gain maps} \label{sec:gain_map}
We consider a subregion $\Omega$ (A or B) of the Levantine Mediterranean and set $T_f=6$ days as the total duration of the experiment. To ensure that trajectories do not leave the domain, we define $\Omega'\subset \Omega$ to be the region from where the drifters are potentially released. For a given point $(x_0,y_0)\in \Omega'$ at a given time $t_0$, the observed trajectory is generated by numerically advecting the reanalysis velocity field $\mathbf{u}^{\text{truth}}$ regarded as the truth flow field. The background field $\mathbf{u}^{\text{back}}$ provided by altimetry is defined on $\Omega$ and assimilating the trajectory is carried by the incremental four-dimensional variational (4D-Var) approach described in {\cite{issa2016modelling}} to correct this background field. We note that the assimilation algorithm has been implemented in python in the framework of this study and is made available for public usage (see the code and data availability statement).   The result of the assimilation is the corrected velocity field $\mathbf{u}^{\text{corr}}$ and the gain (or degradation) over the background is quantified, using the root-mean-square error (RMSE), by the metric
\begin{equation} \label{gain_metric}
    \Delta \text{RMSE}=\underset{t\in [t_0,T_f]}{\text{avg}}\left(\frac{\text{RMSE}(\mathbf{u}^{\text{back}},t)-\text{RMSE}(\mathbf{u}^{\text{corr}},t)}{\text{RMSE}(\mathbf{u}^{\text{back}},t)}\right)\times100
\end{equation}
where, for $N_i$ grid points in longitudes and $N_j$ grid points in latitude, 
\begin{equation} \label{rmse}
    \text{RMSE}(\mathbf{u},t)=\left(\frac{1}{N_iN_j}{\sum_{(x_0,y_0)\in\Omega'}\lVert \mathbf{u}^{\text{truth}}(x_0,y_0,t)-\mathbf{u}(x_0,y_0,t)\rVert^2}\right)^{1/2}
\end{equation}
We note that $\mathbf{u}$ in Equation~(\ref{rmse}) may be the background field $\mathbf{u}^{\text{back}}$ resulting in quantifying the initial deviation from the truth or the corrected field $\mathbf{u}^{\text{corr}}$ giving the error after assimilation.

\begin{figure}[htbp]
    \centering
    \includegraphics[width=0.9\linewidth]{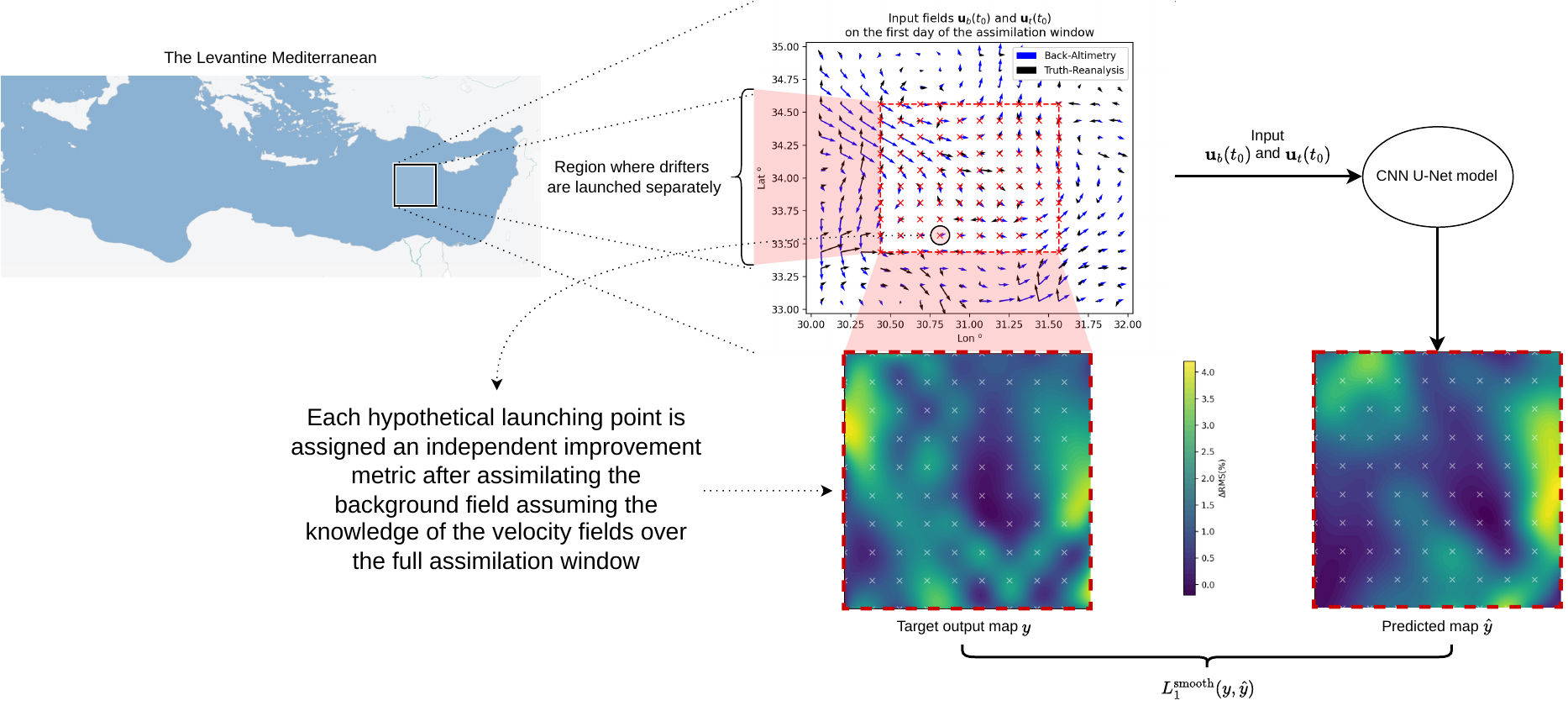}
    \caption{Schematic of the algorithm and construction of the training dataset used to train the proposed deep-learning model. A subregion of the Levantine Mediterranean is selected (later referred as region A), and a synthetic drifter is independently released from each candidate location (red crosses) within the launch domain. For every release location, a data assimilation experiment is performed over the complete assimilation window, and the resulting reduction in the velocity reconstruction error is assigned to that location, producing a target relative-improvement ($\Delta\mathrm{RMSE}$) map. The input to the learning algorithm consists of the background and truth velocity fields on the first day of the assimilation window, while the target output is the corresponding improvement map.}
    \label{fig:summ_framework}
\end{figure}

Thus, for a release point $(x,y)\in \Omega'$ an improvement metric $\Delta \text{RMSE}(x,y)$ is associated (see Figure~\ref{fig:summ_framework}). We note that the assimilation parameters should be tuned according to the region and period of interest. For $T_f=6$ days of assimilation, the parameters we have used are summarized in Table~\ref{tab:assim_param_complete}.  These parameters are tuned a posteriori by a Monte Carlo approach described in Section~\ref{optimal_assim}. 
\subsection{Assimilation parameter calibration} \label{optimal_assim}
\begin{table}[htbp]
    \caption{The set of assimilation parameters maximizing the Monte Carlo estimate of the mean assimilation improvement. The advection time step is fixed to half an hour in all conducted experiments.}
    \label{tab:assim_param_complete}
    \centering
    \begin{tabular}{lccc}
        \toprule
        Parameter & Symbol & Value & Unit \\
        \midrule
        Total duration & $T_f$ & 6 & d\\
        Sub-window length & $T_w$ & 2 & d\\
        Shift (sliding window) & $\sigma_w$ & 1 & d\\
        Filter length & $l$ & 15 & km\\
        Fidelity to background & $\alpha_1$ & 0.001 & --\\
        Divergence penalty & $\alpha_2$ & 0.1 & --\\
        Assimilation learning rate & $\tau$ & 0.001 & --\\
        \botrule
    \end{tabular}
\end{table}
 The set of parameters that maximizes the RMSE reduction depends on the drifter release location and the velocity fields at the time of the assimilation experiment. Therefore, there is no single unique set of optimal parameters. As such, we followed a Monte Carlo approach to estimate the set of assimilation parameters, shown in Table~\ref{tab:assim_param_complete}, maximizing the mean improvement. Synthetic drifters were randomly released across the Levantine Mediterranean and assimilation experiments were conducted for each release location over a box of the same size of the model input (i.e., $2^{\circ}\times2^{\circ}$). We set a physically feasible range of parameters based on some prior experiments we had. The choice of the assimilation parameters is physically plausible: $\alpha_2$, penalizing the divergence of the correction, should be large relative to $\alpha_1$ penalizing the norm of the correction. A lower value for $\alpha_1$ guaranties that the correction field is not small. Both values of $\alpha_1$ and $\alpha_2$ are consistent with the length of the filter $l=15\,\mathrm{km}$ corresponding to a non-local correction. This assimilation configuration allows the correction field to explore a relatively wide region while remaining numerically divergence-free. For more details about the effect of each parameter on the assimilation procedure we refer the reader to \cite{issa2016modelling}.

\subsection{Bagged CNN} 
\begin{figure}[htbp]
    \centering
    \includegraphics[width=0.95\linewidth]{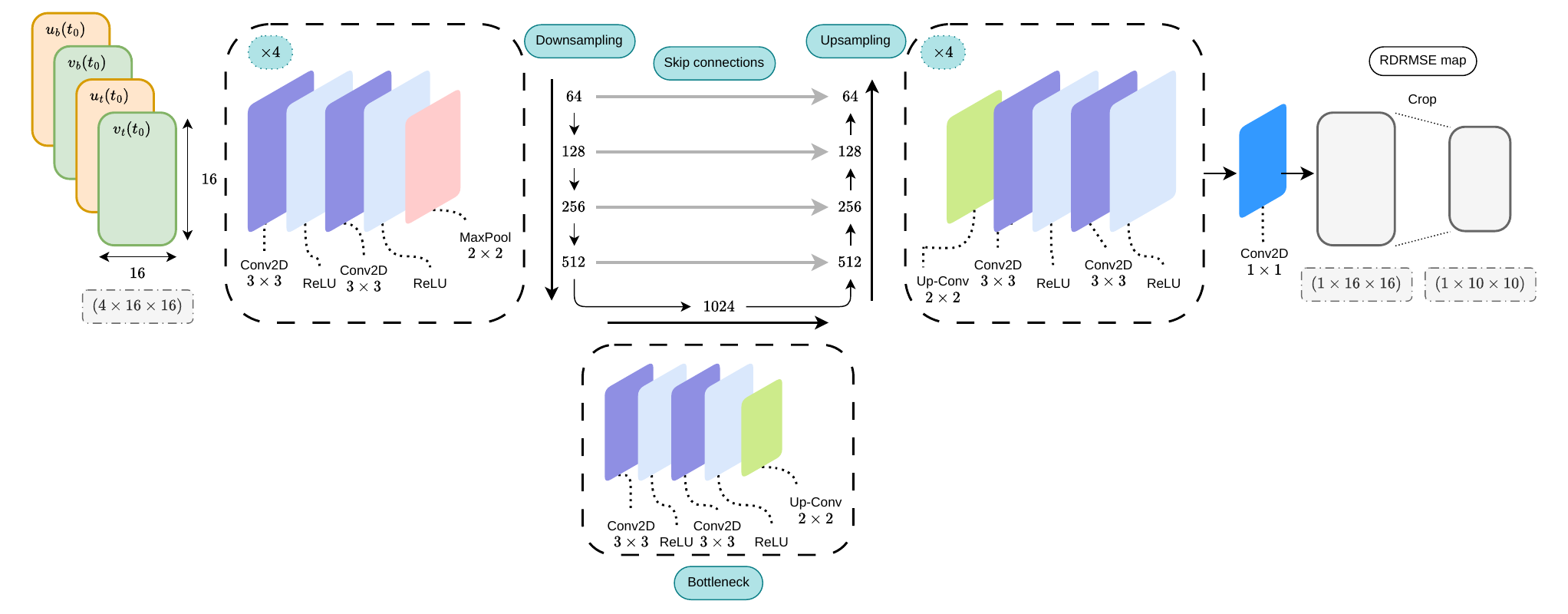}
    \caption{ Architecture of the proposed U-Net model for predicting favorable drifter deployment regions. The network receives the first-day background and truth velocity fields, \(\mathbf{u}_b(t_0)\) and \(\mathbf{u}_t(t_0)\), as four input channels corresponding to the zonal and meridional velocity components. The encoder consists of four downsampling blocks with two \(3\times3\) convolutional layers followed by rectified linear unit (ReLU) activations and max-pooling, progressively increasing the number of feature maps from 64 to 512. A bottleneck layer with 1024 feature maps connects the encoder to a symmetric decoder, where transposed convolutions and skip connections recover the spatial resolution while preserving fine-scale information. A final \(1\times1\) convolution produces the predicted $\Delta\mathrm{RMSE}$ map, and the network is trained using the smooth \(L_1\) loss between the predicted and target improvement maps. Bagging is employed by training multiple independent U-Net models and averaging their predictions to improve robustness and generalization.}
    \label{fig:unet-arch}
\end{figure}\label{sec_model}
The convolutional neural network used in this work is a U-Net architecture \citep{ronneberger2015u} designed to map velocity-field information to a spatial map of expected assimilation improvement. The network has an encoder–decoder structure with skip connections between corresponding resolution levels (see Figure~\ref{fig:unet-arch}). The encoder starts with four input channels, corresponding to the two velocity components from the first day of the background field and the first day of the truth field (assumed to be known at the time of the release experiment). The encoder consists of four convolutional blocks with increasing channel dimensions (\(4\rightarrow 64\rightarrow 128\rightarrow 256\rightarrow 512\)). Each block contains two convolutional layers with (\(3\times 3\)) kernels and unit padding, each followed by a ReLU activation function. After each encoder block, a (\(2\times 2\)) maximum-pooling operation with stride 2 reduces the spatial resolution while increasing the number of learned feature channels.

At the lowest resolution, the network applies a bottleneck convolutional block that increases the number of channels from 512 to 1024. We tested several dropout probabilities in this bottleneck but it showed no significant influence on the final result. The decoder then reverses the encoding process using transposed convolutions to progressively increase the spatial resolution. The decoder channel dimensions decrease as (\(1024\rightarrow 512\rightarrow 256\rightarrow 128\rightarrow64\)). At each decoder level, the upsampled feature map is concatenated with the corresponding encoder feature map through a skip connection, allowing the model to combine high-level contextual information with finer spatial features. After concatenation, another two-layer convolutional block with ReLU activations is applied. A final (\(1\times 1\)) convolution maps the last decoder feature map to a single output channel, representing the predicted improvement map over the domain $\Omega$. Since the target map is defined only on the interior grid points in the domain $\Omega'$, the final output is cropped by three grid cells on each boundary, converting the original (\(16\times 16\)) spatial field to a (\(10\times 10\)) prediction map.

In our context, a sample represents the first day velocity for both truth and background fields as inputs. Since the true and background flows are fully available on the chosen assimilation window, namely six days, the gain map described in Section~\ref{sec:gain_map} is computed for each sample and regarded as the desired output to which our prediction is compared to. We split the available dataset into two fixed years for validation, namely 2008 and 2012, corresponding to approximately 106 samples, and a test set made of the most recent samples, from November 2022 to July 2025 (end of the data record), corresponding to approximately 130 samples. The remaining years from 1993 to 2022 (28 years in total, excluding the validation years and the test samples of late 2022) are available for training. A sensitivity analysis on the number of training years showed that 22 years are sufficient (Table~\ref{tab:hyper_param}).

The neural network is optimized with respect to the $L_1-$smooth function 
\begin{equation*}
L_1^{\text{smooth}}(x,y)=
\begin{cases}
0.5(x-y)^2, & |x-y|<1\\
|x-y|-0.5, & \text{otherwise}
\end{cases}
\end{equation*}
using the Adam optimizer. The number of training epochs was set during the
cross-validation, in which the training and validation losses are
computed at each epoch and training is stopped when
the validation loss does not improve for more than 10 consecutive
epochs (early stopping procedure). The final models are then trained for this
fixed number of epochs (Table~\ref{tab:hyper_param}). The training is repeated twelve times, producing 12 independent models trained under the exact same settings and differing only in their initial weights and the random sampling during training. The final prediction is obtained by bagging (i.e. averaging) the outputs of these models. Table~\ref{tab:hyper_param} presents the selected hyperparameters following multiple sensitivity analyses.

\begin{table}[htbp]
    \caption{Choice of the hyperparameters of the training after tuning.}
    \label{tab:hyper_param}
    \centering
    \begin{tabular}{lcc}
        \toprule
        Hyperparameter & Value & Unit\\
        \midrule
        Training size & 22 & years\\
        Batch size & 32 & samples\\
        Learning rate & $5\times10^{-4}$ & --\\
        Epochs & 26 & --\\
        Ensemble size & 12 & --\\
        \botrule
    \end{tabular}
\end{table}

\subsection{Comparison with a baseline: the unstable manifold deployment}
\label{sec:baseline}

As a baseline, we follow the approach proposed by
\citet{molcard2006directed}, which uses the unstable manifold
of the flow to guide drifter deployment. Lagrangian coherent
structures, and in particular hyperbolic repelling structures,
have been widely used to guide drifter deployment in
oceanographic experiments \citep{molcard2006directed,poje2002drifter}.
Since the truth velocity field is assumed to be available only
on the first day of the assimilation window, we use the
velocity field $\mathbf{u}^{\mathrm{truth}}(t_0)$ as a steady
approximation from which the unstable manifold is computed
\citep{haller2000finding}.

We consider the neighborhood of the unstable manifold $W^u$,
defined as follows:
\begin{equation}
\mathcal{E}^u = \left\{
\mathbf{x} :
\|\mathbf{y}-\mathbf{x}\| \leq l,\;
\mathbf{y}\in W^u
\right\},
\end{equation}
where $l$ is the length of the assimilation smoothing filter
set in Table~\ref{tab:assim_param_complete}.

To define a single release point along the unstable manifold,
we select the point of strongest instantaneous local
hyperbolicity. Let
\begin{equation}
D\mathbf{u} =
\begin{pmatrix}
u_x & u_y \\
v_x & v_y
\end{pmatrix}
\end{equation}
denote the velocity gradient tensor, where
$\mathbf{u}=(u,v)^T$. We define the manifold-guided release
point as
\begin{equation}
\mathbf{x}^{\star} =
\underset{\substack{\mathbf{x}\in W^u\\
\det D\mathbf{u}(\mathbf{x})<0}}
{\operatorname{arg\,min}}
\det D\mathbf{u}(\mathbf{x}).
\end{equation}

For a locally incompressible two-dimensional flow,
\begin{equation}
\nabla\cdot\mathbf{u}
= u_x+v_y
= \operatorname{tr}(D\mathbf{u})
\simeq 0.
\end{equation}
The eigenvalues of $D\mathbf{u}$ therefore satisfy
\begin{equation}
\lambda^2+\det D\mathbf{u}=0,
\end{equation}
and, at locally hyperbolic points where
$\det D\mathbf{u}<0$,
\begin{equation}
\lambda_{\pm}=\pm\sqrt{-\det D\mathbf{u}}.
\end{equation}

Minimizing $\det D\mathbf{u}$ over the locally hyperbolic
portion of $W^u$ therefore identifies the point with the
largest magnitude of the instantaneous stretching and
compression rates. We use this point as the single drifter
release location for the baseline strategy.

\subsection{Evaluation of predicted gain maps and drifter deployment}
\label{sec:evaluation}

We evaluate our strategy against the unstable manifold baseline
through two experiments: a random release experiment and a
single deterministic release experiment. The first experiment
assesses whether the regions identified by our model generally
lead to larger assimilation improvements, without requiring
the drifter to be released at a specific location within the
selected region. The second experiment assesses whether the
model can identify a favorable individual release location
by selecting the point of maximum predicted gain. These two
experiments allow us to evaluate both the regions identified
by the model and its ability to select a single release point.

To evaluate the model's ability to identify favorable release
regions, we classify the predicted improvements $\Delta
\mathrm{RMSE}$ defined in Equation~\eqref{gain_metric} into three
categories. For each $\Delta\mathrm{RMSE}$ map (truth or
predicted), we compute the 0.5 quantile of the positive values,
defining the threshold $\Delta\mathrm{RMSE}^{\star}$. This
threshold separates weaker improvements, hereafter referred
to as neutral, from larger improvements, hereafter referred
to as a positive assimilation effect. Each grid point
$\mathbf{x}_i=(x,y)$ in the launching region is classified as:
positive (blue) corresponding to
$\Delta\mathrm{RMSE}(\mathbf{x}_i)\geq
\Delta\mathrm{RMSE}^{\star}$,
neutral (grey) corresponding to
$0\leq\Delta\mathrm{RMSE}(\mathbf{x}_i)<
\Delta\mathrm{RMSE}^{\star}$,
and negative (orange) corresponding naturally to
$\Delta\mathrm{RMSE}(\mathbf{x}_i)<0$.

The performance of the model in identifying the positive
region is tested against gain maps from the test set and
quantified by the accuracy $\alpha$, given by
\begin{equation}
\alpha =
\frac{TP+TN}{TP+TN+FP+FN}\times100.
\label{eq:accuracy}
\end{equation}
Here, $TP$ stores the number of launching points that were
correctly classified as having a positive assimilation effect.
$TN$ stores the number of launching points correctly
classified as having a non-positive assimilation effect
(neutral or negative). $FP$ corresponds to points that have
a non-positive assimilation effect but were wrongly classified
as having a positive effect. $FN$ corresponds to points that
actually have a positive effect but the model predicts that
their effect is neutral or negative.

Additionally, since 12 independent models are trained,
we evaluate the agreement between their predictions.
For each release point $\mathbf{x}$, we compute
\begin{equation}
\mathcal A(\mathbf{x}) =
\frac{1}{12}\sum_{i=1}^{12}
\mathcal{I}\left(
\Delta\mathrm{RMSE}_{\mathrm{pred}}^{(i)}(\mathbf{x})
\geq \Delta\mathrm{RMSE}^{\star}
\right),
\label{eq:ensemble_agreement}
\end{equation}
where $\mathcal{I}$ is the indicator function and
$\Delta\mathrm{RMSE}_{\mathrm{pred}}^{(i)}$ denotes
the prediction of the $i$th model. The ensemble agreement over the positive region is then classified as following
\begin{align*}
    \text{Ensemble agreement}:= \begin{cases}
        \text{high}, & 10/12 \leq \mathcal  A(\mathbf{x}) \leq 1\\
        \text{medium}, & 7/12 \leq \mathcal A(\mathbf{x}) \leq 9/12\\
        \text{low}, & 1/12 \leq \mathcal A(\mathbf{x}) \leq 6/12
    \end{cases}
\end{align*}

To compare the assimilation effectiveness of the two
deployment strategies, we compute the corresponding
$\Delta\mathrm{RMSE}$ after performing the release experiments.
A direct metric we use to compare the performance of both
approaches is $\mu_t(\cdot)$, defined by
\begin{equation}
\mu_t(\cdot) =
\begin{cases}
\displaystyle
\underset{t}{\operatorname{avg}}
\frac{
\overline{\Delta\mathrm{RMSE}(\cdot)}
}{
\langle\Delta\mathrm{RMSE}(\mathrm{truth})\rangle_g
}
\times100,
& \text{random release experiment}, \\[12pt]
\displaystyle
\underset{t}{\operatorname{avg}}
\frac{
\Delta\mathrm{RMSE}(\cdot)
}{
\max\Delta\mathrm{RMSE}(\mathrm{truth})
}
\times100,
& \text{single deterministic release experiment}.
\end{cases}
\label{eq:mu_t}
\end{equation}
where $(\cdot)$ corresponds to the manifold or our model,
the bar over a quantity denotes an average over the different
drifter releases, and $\langle\cdot\rangle_g$ denotes the
spatial average over the positive region of the true gain
map. The value of $\mu_t$ quantifies the time-averaged
efficiency of the assimilation relative to the assumed true
$\Delta\mathrm{RMSE}$ synthetic map. A negative value
indicates that the deployment results in poorer performance
than the background, whereas a value of 0 indicates no
improvement relative to the background. A value of 100\%
indicates that the deployment matches the reference
improvement, corresponding to the mean true positive
improvement in the random release experiment and the maximum
true improvement in the single release experiment.
\subsubsection{Random release experiment}
\label{sec:random_release}

We first compare the assimilation gain obtained from drifters
released within the region identified by our approach with
that obtained from drifters released in the neighborhood
$\mathcal{E}^u$ of the unstable manifold, defined in
Section~\ref{sec:baseline}. The initial positions of 50
independent drifters are uniformly sampled in both deployment
regions, namely the region selected by the model and the
neighborhood of the unstable manifold. An independent
assimilation experiment is performed for each release point,
and the resulting improvements are averaged over the 50
releases.

This comparison provides a physics-based benchmark for
assessing whether the spatial regions identified from the
predicted gain maps lead to larger improvements over the
background flow.

\subsubsection{Single deterministic release experiment}
\label{sec:single_release}

We also consider a single drifter deployment experiment.
For our method, we select the location corresponding to
the maximum predicted gain. For the baseline, we select
the point of strongest instantaneous local hyperbolicity
along the unstable manifold, as defined in
Section~\ref{sec:baseline}. This experiment allows us to
assess whether the location of maximum gain predicted by
the CNN leads to a larger assimilation improvement than
the manifold-guided release point.

Both experiments are performed over the testing dataset
in Region A. The random release experiment is subsequently
extended to an independent spatial region and time period,
as described in Section~\ref{discussion}.

\section{Results}\label{results}

\subsection{Prediction of assimilation-gain maps in Region A} \label{prediction_results}

\begin{figure}[htbp]
    \centering
    \includegraphics[width=1.0\linewidth]{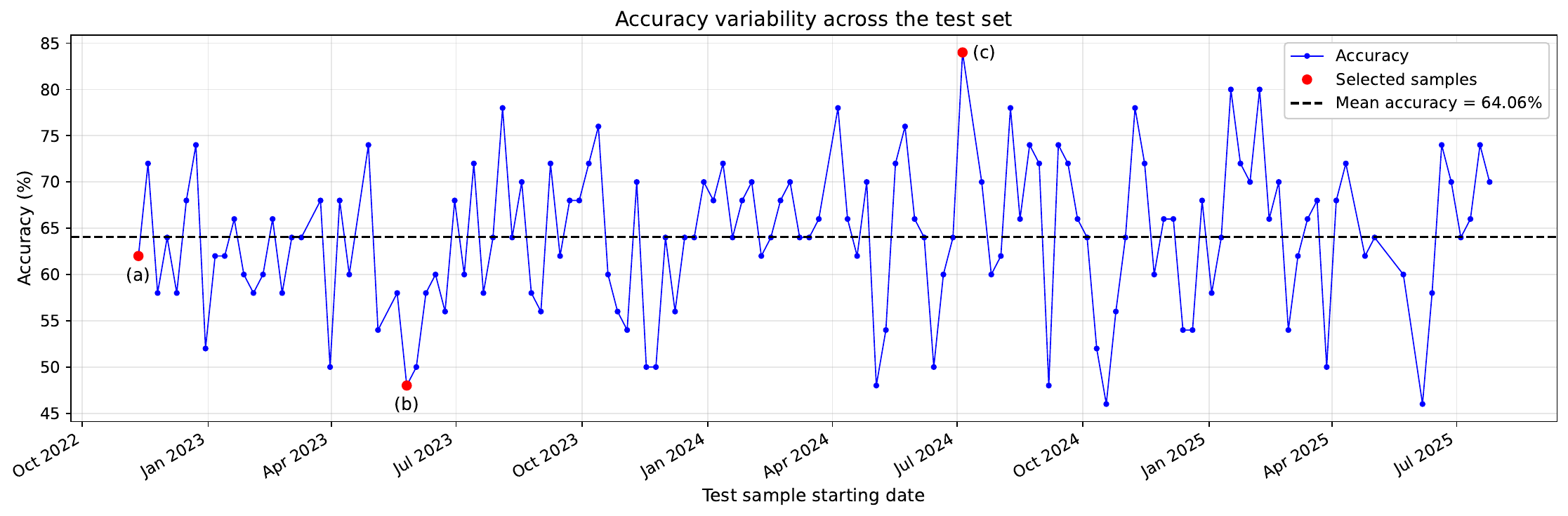}
    \caption{The variability of the accuracy of the bagged model prediction over the ordered test samples. The accuracy of chosen samples (Figure~\ref{fig:predictions}) is shown in red.}
    \label{fig:accuracy-global}
\end{figure}

\begin{figure}[htbp]
    \centering
    \includegraphics[width=0.62\linewidth]{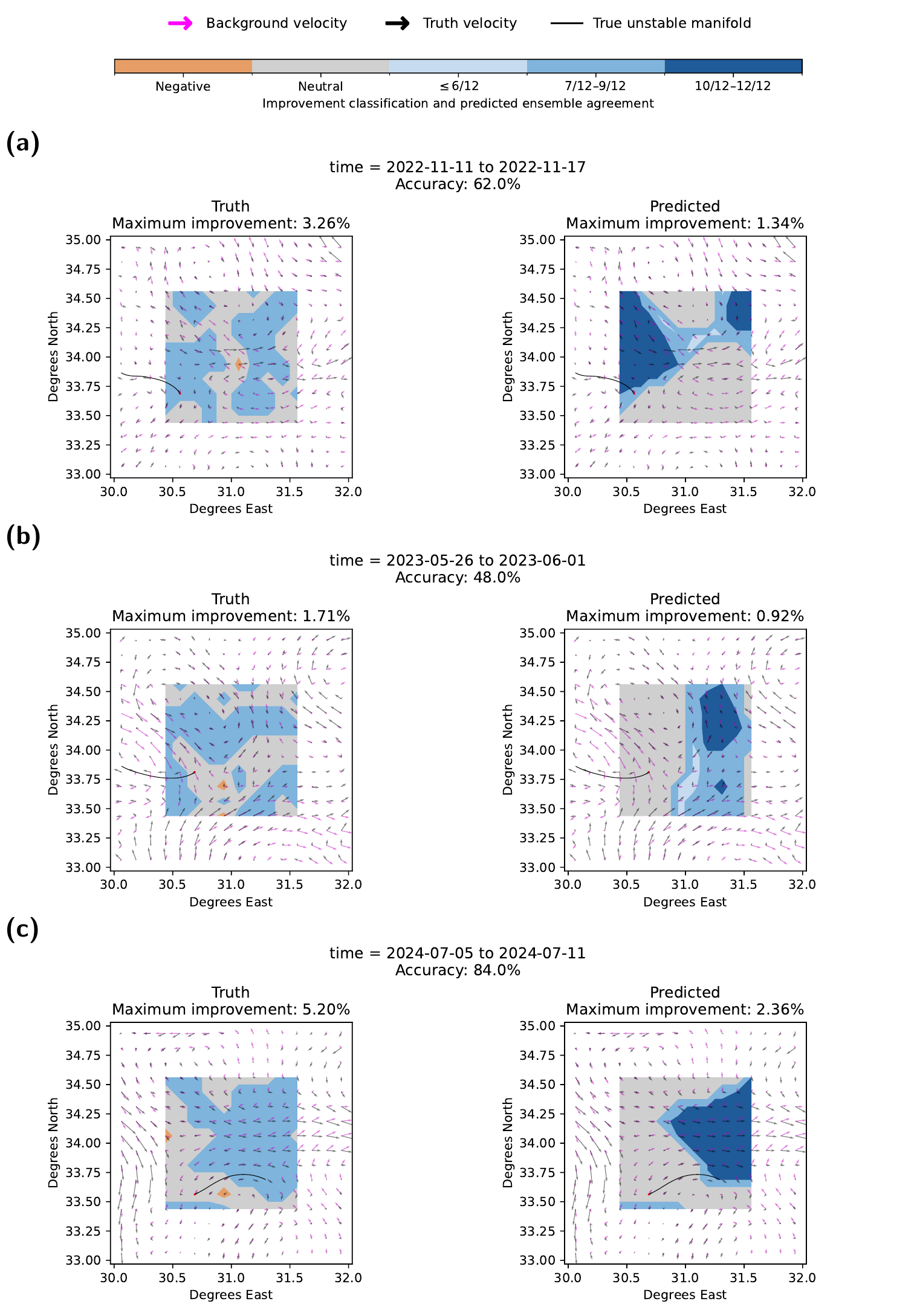}
    \caption{Three samples from the test set, panels (a)--(c). On the left we have the true improvement map classification. On the right we display the bagged prediction of the model. The first day of both true (black) and background (magenta) velocity fields is plotted. We also show the unstable manifold of the true field on the first day (black line). The accuracy metric, computed on the bagged output, along with the colors representing the assimilation effect categories (positive: blue, neutral: grey, negative: orange) are introduced in Section~\ref{sec:evaluation}. The shades of blue serve as an indicator for the ensemble agreement defined in Equation~(\ref{eq:ensemble_agreement}). The notation $k/12$ defined in Equation~(\ref{eq:ensemble_agreement}) means that $k$ models over the 12 trained model predict a positive assimilation effect on the corresponding points. Maximum improvement values are also shown above each map.}
    \label{fig:predictions}
\end{figure}

The model performance is assessed on all samples in the
testing set. Figure~\ref{fig:accuracy-global} shows the accuracy achieved for each
test sample, with a mean accuracy of 64.06\%. This indicates
that, on average, approximately 64\% of the grid points are
correctly classified as having a positive assimilation effect. The accuracy varies considerably across
the test samples, ranging approximately between 45\% and
85\%. Although this metric measures the ability of the CNN
to identify favorable release regions, it does not directly
quantify the assimilation improvement obtained from releasing
a drifter in these regions. The latter is assessed by
comparison with the unstable manifold baseline in
Section~\ref{drif_results_regionA}.
Figure~\ref{fig:accuracy-global} provides an overall view of the prediction accuracy
over the testing period. We now examine the spatial structure
of the predicted improvement maps using three selected
samples, denoted (a), (b), and (c) in Figure~\ref{fig:accuracy-global}. The
corresponding true and predicted improvement maps are
displayed in Figure~\ref{fig:predictions}.

A common observation is that the CNN output is generally
smoother than the true map. In particular, the true positive
regions may have a complex spatial structure, with several
separated regions of high assimilation improvement, which
the model does not fully reproduce. This can be observed in
Figure~\ref{fig:predictions}(b), where the model achieves an accuracy of 48\%.
On the other hand, when the true positive region is more
spatially connected, as in Figure~\ref{fig:predictions}(c), the model performs
better, reaching an accuracy of 84\%. This suggests that
the model is more successful in identifying larger, connected
regions of positive assimilation improvement than smaller,
separated regions.

Figure~\ref{fig:predictions} also reports the ensemble agreement of the 12
independently trained models, as defined in Section~\ref{sec:evaluation}.
Regions of high agreement are shaded in dark blue, while
lighter shades correspond to lower agreement. We observe
that the agreement is generally higher when the true
positive region has a less complex spatial structure,
particularly in Figure~\ref{fig:predictions}(c).

Regarding the values of $\Delta\mathrm{RMSE}$, we report
the maximum value corresponding to each map in Figure~\ref{fig:predictions}.
The magnitude of the predicted improvements is consistent
with that of the improvements actually obtained after
assimilation, without a systematic bias
(see Figure~\ref{fig:pred-vs-actual-det-rand-A} and subsequent discussion). The order of magnitude of the true $\Delta\mathrm{RMSE}$ values
is found to be relatively low. This is because the error
reduction is computed over the complete box $\Omega'$, as mentioned
in Section~\ref{sec:gain_map}, whereas only the trajectory of a
single drifter over six days is assimilated. Such a trajectory
mainly constrains the velocity field in the vicinity of its path;
away from it, the corrected field remains close to the background
field. Averaging the error over the complete box therefore dilutes
the local improvement, which results in modest values of
$\Delta\mathrm{RMSE}$ even for the most favorable release locations.

Finally, we observe that the unstable manifold, also shown
in Figure~\ref{fig:predictions}, does not necessarily pass through the regions
associated with the largest assimilation improvements.
This suggests that locations favoring trajectory separation
do not always correspond to locations maximizing the
improvement obtained through assimilation. We investigate
this further by comparing the actual assimilation performance
of both deployment strategies in the following section.

\subsection{Drifter deployment performance in Region A}\label{drif_results_regionA}

\begin{figure}[htbp]
    \centering
    \includegraphics[width=\linewidth]{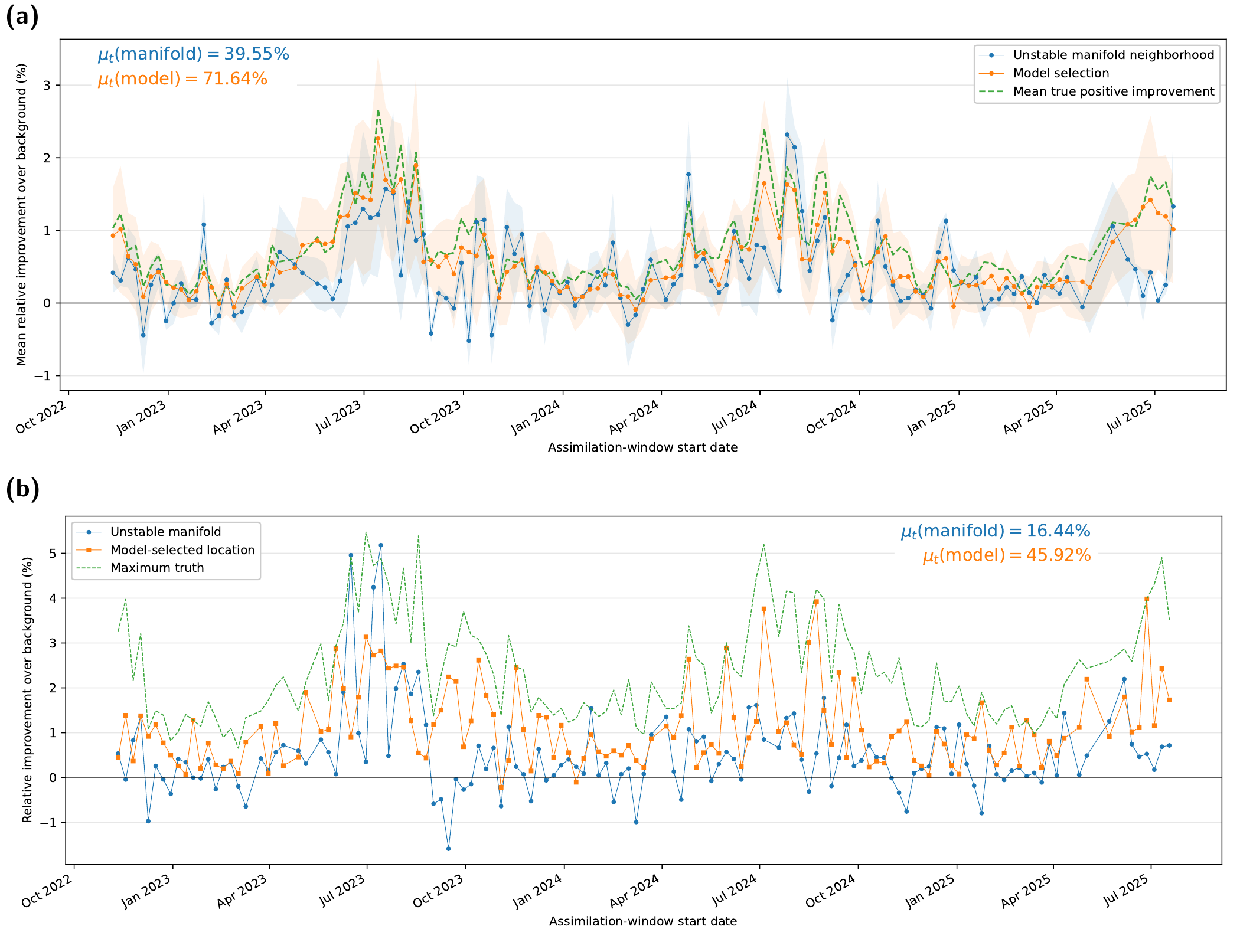}
    \caption{Time series over the testing set of the improvement over the background field when releasing drifters according to the experiments described in Section~\ref{sec:evaluation}. (a) Random release experiment: mean improvement (\%) $\pm$ 1 standard deviation over the background flow for 50 independent random releases in the region selected by the model as having a positive effect (orange) and in a neighborhood of the unstable manifold (blue). The spatial mean of the true map over its positive region is plotted in green. (b) Single deterministic release experiment: improvement over the background flow when releasing a drifter where the improvement is predicted to be maximal (orange) and on the unstable manifold (blue). The maximum value of $\Delta\text{RMSE}$ of the true map is plotted in green. $\mu_t$, defined in Equation~(\ref{eq:mu_t}), is the time average of the quotient of the orange (or blue) curve and the green curve.}
    \label{fig:improv-global-A-rand-det}
\end{figure}

Both experiments described in Section~\ref{sec:evaluation} are performed on
all samples in the testing set. The relative improvement
over the background state associated with each experiment
is reported in Figure~\ref{fig:improv-global-A-rand-det}, along with the reference improvement
computed from the true $\Delta\mathrm{RMSE}$ maps.
Overall, the CNN-guided deployment outperforms the unstable
manifold-based strategy in both experiments. In the random
release experiment, we obtain
$\mu_t(\mathrm{model})=71.64\%$, compared with
$\mu_t(\mathrm{manifold})=39.55\%$. Similarly, in the single
deterministic release experiment, we obtain
$\mu_t(\mathrm{model})=45.92\%$, compared with
$\mu_t(\mathrm{manifold})=16.44\%$. These results indicate
that the regions and individual release locations selected
by our model lead, on average, to larger assimilation
improvements than those selected using the unstable manifold.

In the random release experiment (Figure~\ref{fig:improv-global-A-rand-det}a), the mean
improvement obtained from the 50 independent releases within
the model-selected region generally follows the mean true
positive improvement. In comparison, the improvement
associated with the unstable manifold neighborhood exhibits
larger variations and more frequent negative
$\Delta\mathrm{RMSE}$ values. This suggests that the regions
identified by the CNN provide more reliable release
locations than the unstable manifold neighborhood.

For the single deterministic release experiment (Figure~\ref{fig:improv-global-A-rand-det}b),
both release strategies generally yield smaller improvements
than the maximum improvement of the true
$\Delta\mathrm{RMSE}$ map. Nevertheless, the location
selected by the CNN leads to larger improvements than the
manifold-guided release point in most test samples. We also
observe that negative $\Delta\mathrm{RMSE}$ values are
less likely to occur for the CNN-selected location.

While Figure~\ref{fig:accuracy-global} assesses how accurately the model identifies
positive assimilation regions, Figure~\ref{fig:improv-global-A-rand-det} demonstrates the
benefit of using these predictions to guide drifter deployment.
In particular, despite the moderate classification accuracy,
the model-selected release locations lead to significant
improvements compared with the baseline.

We also observe considerable temporal variability in the
assimilation improvements across the testing period.
The possible relation between this variability and the
properties of the reference velocity field is further
discussed in Section~\ref{discussion}.

\subsection{Evolution of assimilation improvement and predicted gains}

So far, we have compared the assimilation performance of
both deployment strategies over the testing period, using
the improvement computed over the complete six-day
assimilation window. We now investigate how this improvement
evolves during the assimilation window, to assess whether
the advantage of the CNN-guided deployment is maintained
over time.
\begin{figure}[htbp]
    \centering
    \includegraphics[width=\linewidth]{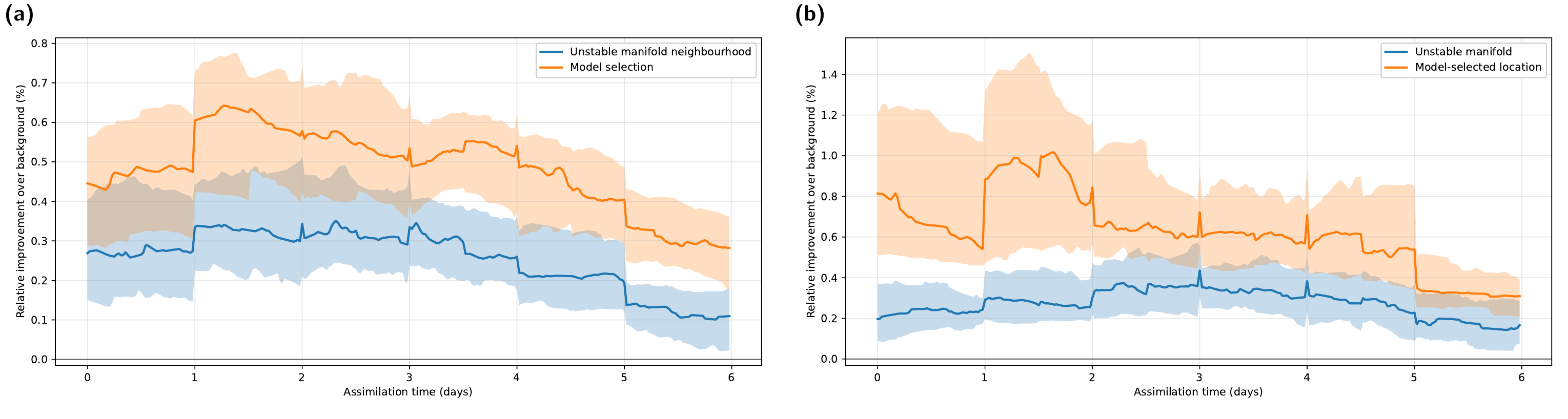}
    \caption{Evolution of the median relative improvement over the background field during the six-day assimilation window in Region A, for the CNN-guided and the unstable manifold-guided releases, computed over all test samples, with the 40\,\%--60\,\% quantile band: (a) random release experiment (all 50 random releases and test samples); (b) single deterministic release experiment.}
    \label{fig:comparison-median-A-det-rand}
\end{figure}
Figure~\ref{fig:comparison-median-A-det-rand} shows the evolution of the median relative
improvement across all test samples during the six-day
assimilation window. For the random release experiment,
the improvement corresponding to each sample is averaged
over the 50 random releases. The 40\%--60\% quantile band
therefore reflects the variability across test samples
in both experiments.

We observe that the CNN-guided release outperforms the
unstable manifold-guided release throughout the assimilation
window, for both random and single deterministic releases.
Although the improvement varies during the first days,
it generally decreases towards the end of the assimilation
window. In both cases, this
behavior may be partly explained by the fact that the
CNN and the computed manifold use only the first day of the
velocity fields, whereas the improvement depends on the
subsequent evolution of both the true and the altimetry velocity
fields, which cannot be predicted by either approach.

\begin{figure}[htbp]
    \centering
    \includegraphics[width=\linewidth]{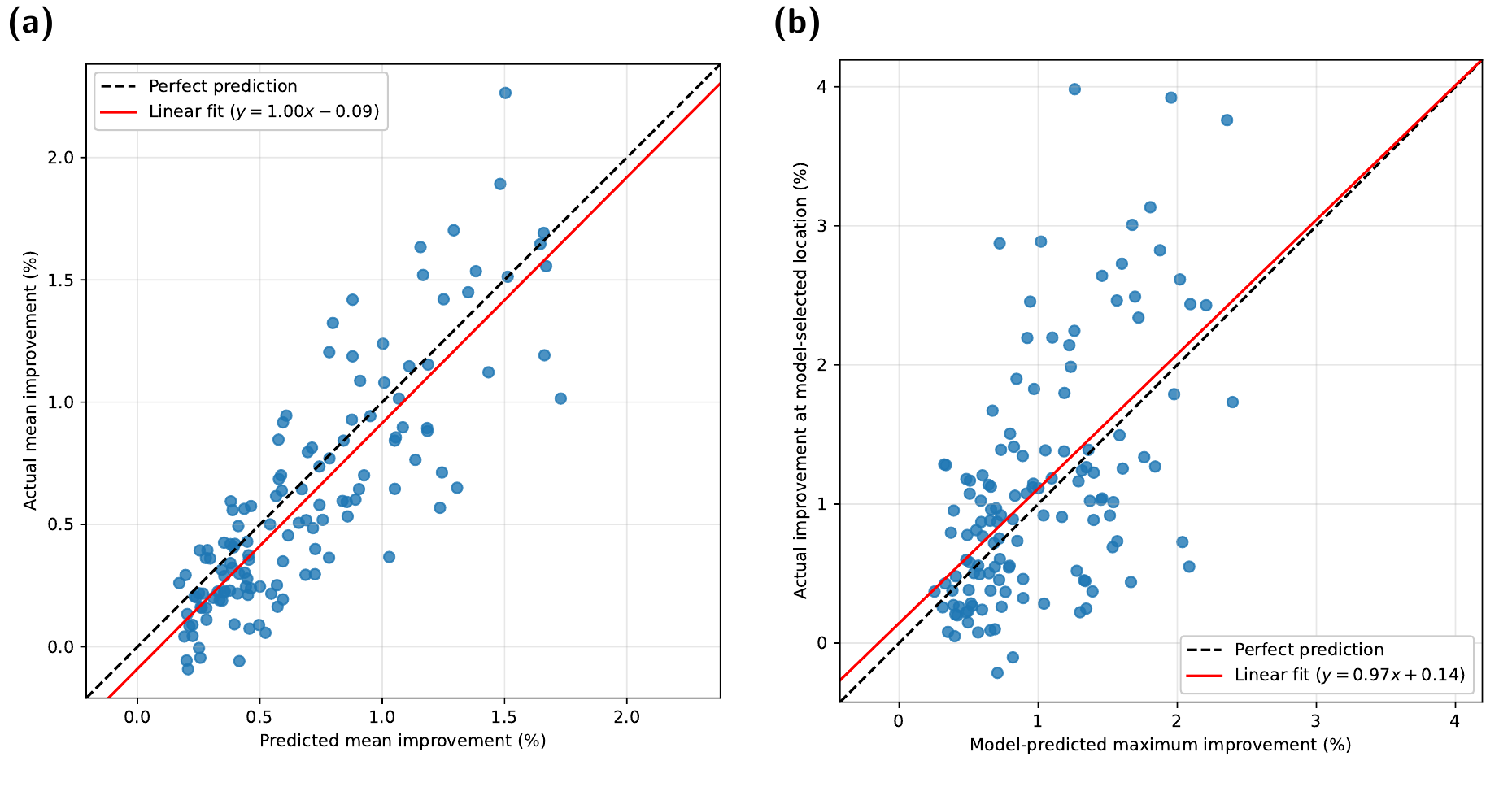}
    \caption{Relation between the actual improvement resulting from the release experiments and the CNN-predicted improvement over all test samples. Each point corresponds to one test sample. (a) Random release experiment: mean improvement predicted by the model (averaged over the predicted positive region) against the actual mean improvement (averaged over the random deployments); correlation coefficient $\rho=0.844$. (b) Single deterministic release experiment: maximum improvement predicted by the model against the actual improvement at the selected location; correlation coefficient $\rho=0.570$. The black dashed line indicates a perfect prediction and the red line shows the least-squares linear fit, whose equation is given in the legend.}
    \label{fig:pred-vs-actual-det-rand-A}
\end{figure}

So far, we have assessed the assimilation improvements
associated with the release locations suggested by our
algorithm. We now examine the predicted improvement values
themselves. Figure~\ref{fig:pred-vs-actual-det-rand-A} compares the improvement predicted
by the CNN with the actual improvement obtained after
assimilation for both experiments.
In the random release experiment (Figure~\ref{fig:pred-vs-actual-det-rand-A}a), the model
prediction averaged over the positive region exhibits an
approximately linear relation with the mean improvement
over the 50 random releases, with a correlation coefficient
of $\rho=0.844$. Moreover, the least-squares fit
($y=1.00x-0.09$) is nearly parallel to the perfect-prediction
line, with a slight average overestimation of about
$0.09$ percentage points. This indicates that the model
predictions provide a nearly unbiased estimate of the mean
assimilation effect within the selected region.

For the single deterministic release experiment
(Figure~\ref{fig:pred-vs-actual-det-rand-A}b), the relation between the maximum predicted
improvement and the actual improvement obtained at the
corresponding release location is weaker, with a correlation
coefficient of $\rho=0.570$. The fitted line
($y=0.97x+0.14$) also remains close to the perfect-prediction
line, indicating no systematic bias, but the points are more
widely scattered around it. This suggests that the model
is more reliable in predicting the mean improvement over
a region than the improvement associated with an individual
release point.

\section{Discussion}\label{discussion}
The experiments performed on the test samples confirmed that a CNN guided drifter release can outperform traditional manifold-based launching strategies given the knowledge of both background and truth velocities on the first day of the assimilation time window. Although the CNN predicted improvement maps tend to underestimate the true $\Delta\text{RMSE}$ values, the model selected regions resulted in significant improvements. Now we will further investigate the robustness of our approach by considering  out-of-sample predictions and practical limitations. As previously stated, the test set provides a distribution of velocities that the model did not see during training in the same geographical region. We now wish to extend our generalization performance to a new geographical region, namely region B shown in Figure~\ref{fig:regionb_map}.

\subsection{Out of region generalization test}
\begin{figure}[htbp]
    \centering
    \includegraphics[width=\linewidth]{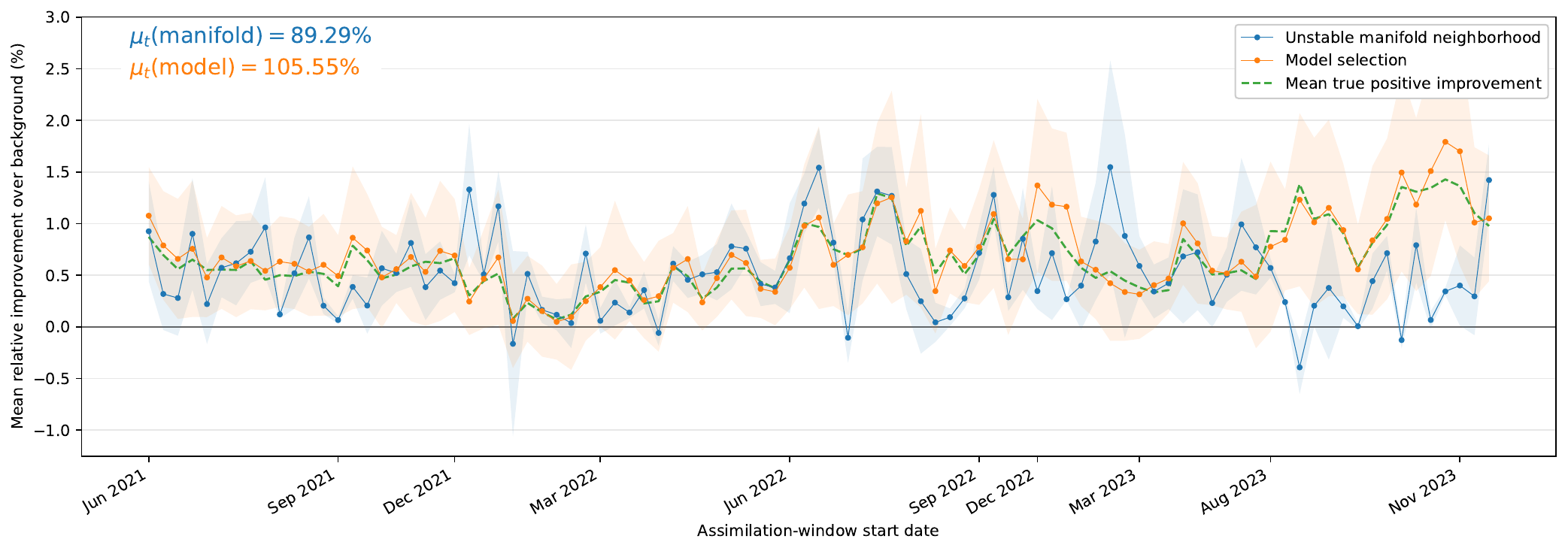}
    \caption{Results of the experiments in region B. Time series of the mean improvement (\%) $\pm$ 1 standard deviation over the background flow for 50 independent random release in the region selected by the model (orange) and in a neighborhood of the unstable manifold (blue). The spatial mean of the true map over its positive region is also plotted in green. $\mu_t$, defined in Equation~(\ref{eq:mu_t}), is the time average of the quotient of the orange (or blue) curve and the green curve.}
    \label{fig:improv-global-rand-B}
\end{figure}

We now consider a new region and refer to it by region B (see Figure~\ref{fig:regionb_map}). The flow field data is taken between June 2021 and November 2024, where samples are separated by a seven days time interval. We use the U-Net trained for Region A in the exact same experimental setting. The same U-Net model trained on Region A is then evaluated on samples from Region B between 2021 and 2024, using the first-day background and truth velocity fields as inputs and following the same experimental setup as in Region A without any retraining. Given the output of our model, we perform the same experiments described in Section~\ref{sec:evaluation} and report the results of the random release in Figure~\ref{fig:improv-global-rand-B}.

As experiments in region A suggested, performing the deployment experiment in region B also supports the claim that the CNN-guided release outperforms, on average, the unstable manifold release. Additionally, as it was also observed in regions A, drifters seeded in the region suggested by our model are less likely to cause field degradation compared to the manifold guided deployment. Further, the performance of our method in region B appears to be, on average, aligned with the expected optimal assimilation improvement with $\mu_t(\text{model})\approx100\%$. Values of $\mu_t$ exceeding $100\%$ can be explained by the fact that the true $\Delta\mathrm{RMSE}$ map is computed only at the grid points of the coarse altimetry grid, whereas the random releases are performed anywhere within the positive region. Drifters are therefore mostly released at off-grid points, some of which yield a larger improvement than the values recorded by the true map at the neighboring grid points.

\subsection{Input distribution shift between regions}
\label{sec:distribution_shift_results}
\begin{figure}[htbp]
    \centering
    \includegraphics[width=0.6\linewidth]{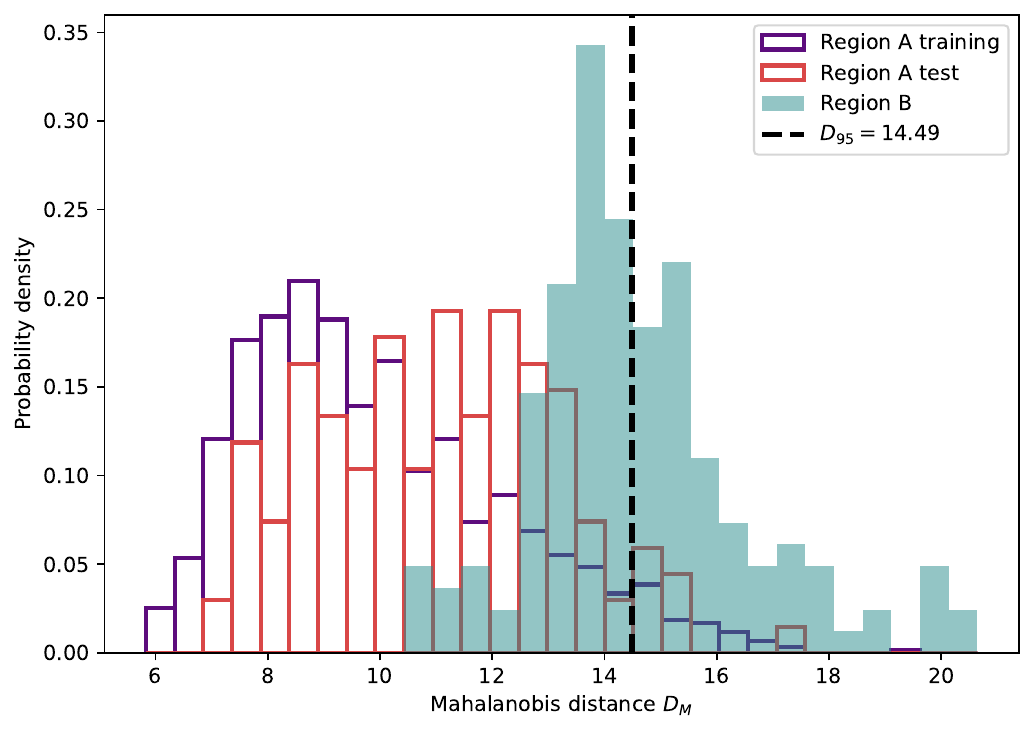}
    \caption{Mahalanobis-distance distributions of the training set, the Region A test set, and Region B relative to the training distribution. Distances are computed in the principal component analysis (PCA) space obtained from the training data (95\% retained variance). The dashed vertical line marks the empirical 95th percentile of the training distances ($D_{95}=14.49$).}
    \label{fig:mahal_hist}
\end{figure}

Figure~\ref{fig:mahal_hist} shows the distributions of the Mahalanobis distances (defined in Appendix~\ref{app:pca_mahalanobis}) for the Region A training set, the Region A test set, and Region B. This distance measures how far a given input velocity field is from the mean of the Region A training set, accounting for the covariance structure of the training data. The Region A test distribution remains
relatively close to the training distribution, with a mean Mahalanobis
distance increasing from 9.95 for the training set to 11.06 for the test
set. Accordingly, only $f_{95}=6.06\,\%$ of the Region A test samples
exceed the training threshold, compared with $5.06\,\%$ of the training
samples.

A considerably larger shift is observed for Region B. Its mean
Mahalanobis distance increases to 14.61, and
$f_{95}=43.75\,\%$ of its samples exceed $D_{95}$. Thus, nearly half of
the inputs from the new geographical region have a covariance-adjusted
distance larger than that of 95\,\% of the training samples. This
indicates that the application of the model to Region B involves a
substantially larger input distribution shift than its application to
unseen times within Region A. The performance obtained in Region B is
therefore particularly relevant, since the model-selected deployments
remain effective despite being applied to a set of velocity fields that
is statistically less represented by the training data.
\subsection{Relation between assimilation improvements and vorticity magnitude}
Another observation from the results in Region A is the
considerable variability in assimilation improvement
across the testing period (Figure~\ref{fig:improv-global-A-rand-det}). To investigate
whether this variability is related to the properties
of the reference velocity field, we examine the relation
between the mean true $\Delta\mathrm{RMSE}$ and the root-mean-square (RMS)
relative vorticity of the reanalysis field.
\begin{figure}[htbp]
    \centering
    \includegraphics[width=0.5\linewidth]{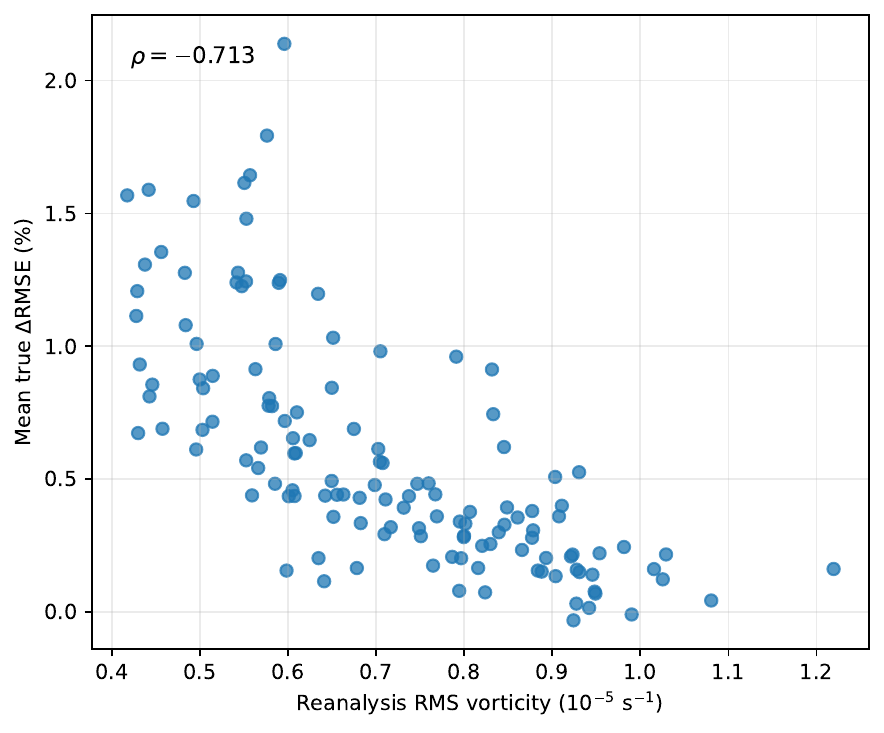}
    \caption{Mean true $\Delta\text{RMSE}$ plotted against the RMS vorticity of the reanalysis field. The correlation coefficient is $\rho=-0.713$.}
    \label{fig:vorticity_correlation}
\end{figure}
As shown in Figure~\ref{fig:vorticity_correlation}, we observe a strong negative
correlation ($\rho=-0.713$) between these quantities.
This suggests that periods characterized by stronger
rotational activity are generally associated with smaller
assimilation improvements, possibly reflecting the
increased difficulty of reconstructing velocity fields
with stronger spatial gradients from sparse Lagrangian
observations. Although this provides a possible explanation
for part of the temporal variability in the assimilation
improvement, it does not establish a direct relation
between the presence of eddies and the spatial distribution
of favorable release locations.
\subsection{Limitations}

The present study considers an idealized setting in which the initial ocean state and the background velocity field are assumed to be available at the time of drifter deployment. In practice, however, oceanographic products are subject to delivery delays, and near-real-time estimates may be less accurate than the reanalysis \citep{escudier2021high,taburet2019duacs}. Furthermore, the reanalysis velocity field is assumed to represent the true ocean state, although the latter is never known exactly. The objective of this study is to develop a computationally efficient framework for identifying favorable drifter deployment locations and assess its potential under these idealized conditions, rather than to establish its operational performance. Importantly, the same assumptions are adopted for both the proposed learning-based approach and the reference deployment strategy, ensuring a consistent basis for comparison. Although the proposed framework could be adapted to operational settings, further evaluation using the oceanographic information actually available at the time of deployment is required to assess its practical performance.

\section{Conclusions}\label{conclusion}
In this article, given the knowledge of the initial state of
background and truth velocity fields, we adapted a bagged ensemble
of Convolutional Neural Networks to predict assimilation effects,
and hence guide drifter release experiments in the Eastern
Mediterranean. The ensemble of independent trained models not only
suggests favorable release locations, but also provides a
quantification of the uncertainty encountered in our predictions.
After training the CNN ensemble on synthetic assimilation
experiments, the predictive performance of our model is then
assessed by comparing the CNN guided release with a traditional
release strategy based on manifolds of the velocity fields.
The drifter deployment experiments are performed on samples
pooled from two different geographical regions spanning different
velocity regimes.

In Region A, drifters released randomly within the
region suggested by the CNN recovered, on average over the
assimilation window, $71.64\%$ of the improvement obtained
from the most favorable region of the true gain map, compared
with $39.55\%$ for drifters released near the unstable manifold.
When a single drifter is released, the location suggested by the
CNN recovered $45.92\%$ of the maximum achievable improvement,
compared with $16.44\%$ for the manifold-based location. In Region B,
where the CNN was applied without retraining, random releases
recovered approximately $100\%$ and $89.29\%$ of this improvement for the
CNN-guided and manifold-based strategies, respectively.

In fact, the release experiments confirm that, under a
distribution shift of model inputs, the CNN guided deployment
remains a reliable strategy and outperforms, on average,
the unstable manifold-based release.

\section*{Abbreviations}
\begin{description}
\item[4D-Var] four-dimensional variational (data assimilation)
\item[CNN] convolutional neural network
\item[PCA] principal component analysis
\item[ReLU] rectified linear unit
\item[RMS] root mean square
\item[RMSE] root-mean-square error
\item[$\Delta\mathrm{RMSE}$] relative reduction of the RMSE with respect to the background field (assimilation gain), Equation~(\ref{gain_metric})
\end{description}

\begin{appendix}
\section{PCA representation and Mahalanobis distance}
\label{app:pca_mahalanobis}

This appendix provides additional mathematical details on the
dimensionality reduction and statistical-distance measure used in
Section~\ref{sec:distribution_shift_results}. The objective is to construct a
measure of how different an input velocity field is from the variability
represented by the Region A training inputs. All transformations are
therefore determined exclusively from the training set and are
subsequently applied without modification to the Region A test set and
Region B.

\subsection{Principal component representation}

We use Principal Component Analysis (PCA) to reduce the
dimension of the input velocity fields while retaining
most of their variability. Each model input consists of
the background and true velocity components,
$(U_b,V_b,U_t,V_t)$, defined on a $16\times16$ grid.
After flattening and concatenating the four fields,
each sample is represented by
\begin{equation}
    \mathbf{x}_i \in \mathbb{R}^{d},
    \qquad d=4(16)(16)=1024.
\end{equation}

PCA is applied to the Region A training inputs. The
principal components are obtained from the eigenvectors
of the training covariance matrix, ordered by decreasing
eigenvalues $\lambda_1\geq\cdots\geq\lambda_d$.
We retain the smallest number of components $p$ that
explain at least $95\%$ of the total variance, i.e.,
\begin{equation}
    \frac{\sum_{j=1}^{p}\lambda_j}
    {\sum_{j=1}^{d}\lambda_j}\geq 0.95.
\end{equation}
For the present training set, this gives $p=113$.

Let $\overline{\mathbf{x}}$ denote the mean of the training
inputs and $Q_p$ the matrix containing the first $p$
principal components. An arbitrary input $\mathbf{x}$
is then represented in the reduced space by
\begin{equation}
    \mathbf{z}=Q_p^T(\mathbf{x}-\overline{\mathbf{x}})
    \in\mathbb{R}^{p}.
\end{equation}
The mean $\overline{\mathbf{x}}$ and the projection matrix
$Q_p$ are computed only from the training inputs.
The Region A test and Region B samples are projected
using the same transformation, allowing their distributions
to be compared directly with the training distribution.

\subsection{Mahalanobis distance}

Once the inputs are represented in the reduced space, a distance is
required to quantify how different an individual sample is from the
training data. An Euclidean distance from the training mean would be
\[
    D_E(\boldsymbol{z})
    =
    \left\|
    \boldsymbol{z}-\boldsymbol{\mu}_{\mathrm{tr}}
    \right\|_2,
\]
where $\boldsymbol{\mu}_{\mathrm{tr}}$ is the mean of the projected
training samples. This distance, however, treats deviations along all
directions equally and does not account for the covariance structure of
the training data.

Let $\boldsymbol{\Sigma}_{\mathrm{tr}}$ denote the covariance of the
projected training samples. Its eigendecomposition can be written as
\[
    \boldsymbol{\Sigma}_{\mathrm{tr}}
    =
    \boldsymbol{V}
    \boldsymbol{\Lambda}_z
    \boldsymbol{V}^T,
\]
where
\[
    \boldsymbol{\Lambda}_z
    =
    \operatorname{diag}
    (\lambda_{z,1},\ldots,\lambda_{z,p}).
\]
For a projected sample $\boldsymbol{z}$, define its displacement from the
training mean in this eigenvector basis as
\[
    \boldsymbol{y}
    =
    \boldsymbol{V}^T
    (\boldsymbol{z}-\boldsymbol{\mu}_{\mathrm{tr}}).
\]
The coordinate $y_j$ is therefore the displacement along a direction
whose training variance is $\lambda_{z,j}$. A standardized squared
distance can then be defined as
\[
    D_M^2(\boldsymbol{z})
    =
    \sum_{j=1}^{p}
    \frac{y_j^2}{\lambda_{z,j}}.
\]
Since
\[
    \boldsymbol{\Sigma}_{\mathrm{tr}}^{-1}
    =
    \boldsymbol{V}
    \boldsymbol{\Lambda}_z^{-1}
    \boldsymbol{V}^T,
\]
we obtain
\[
\begin{aligned}
    D_M^2(\boldsymbol{z})
    &=
    (\boldsymbol{z}-\boldsymbol{\mu}_{\mathrm{tr}})^T
    \boldsymbol{V}
    \boldsymbol{\Lambda}_z^{-1}
    \boldsymbol{V}^T
    (\boldsymbol{z}-\boldsymbol{\mu}_{\mathrm{tr}})
    \\
    &=
    (\boldsymbol{z}-\boldsymbol{\mu}_{\mathrm{tr}})^T
    \boldsymbol{\Sigma}_{\mathrm{tr}}^{-1}
    (\boldsymbol{z}-\boldsymbol{\mu}_{\mathrm{tr}}).
\end{aligned}
\]
The Mahalanobis distance is consequently
\[
    D_M(\boldsymbol{z})
    =
    \sqrt{
    (\boldsymbol{z}-\boldsymbol{\mu}_{\mathrm{tr}})^T
    \boldsymbol{\Sigma}_{\mathrm{tr}}^{-1}
    (\boldsymbol{z}-\boldsymbol{\mu}_{\mathrm{tr}})
    }.
\]

The normalization by $\lambda_{z,j}$ is important for its interpretation.
A deviation along a direction exhibiting large variability in the
training data contributes less to $D_M$, while a deviation along a
direction with little training variability contributes more. Thus,
$D_M$ does not measure only the absolute separation of a sample from the
training mean, but its separation relative to the multivariate
variability observed during training.

This can also be seen by defining the transformed coordinates
\[
    \boldsymbol{w}
    =
    \boldsymbol{\Lambda}_z^{-1/2}
    \boldsymbol{V}^T
    (\boldsymbol{z}-\boldsymbol{\mu}_{\mathrm{tr}}).
\]
For the training data, this transformation gives
\[
    \operatorname{Cov}(\boldsymbol{w})
    =
    \boldsymbol{I},
\]
and
\[
\begin{aligned}
    \|\boldsymbol{w}\|_2^2
    &=
    (\boldsymbol{z}-\boldsymbol{\mu}_{\mathrm{tr}})^T
    \boldsymbol{V}
    \boldsymbol{\Lambda}_z^{-1}
    \boldsymbol{V}^T
    (\boldsymbol{z}-\boldsymbol{\mu}_{\mathrm{tr}})
    \\
    &=
    D_M^2(\boldsymbol{z}).
\end{aligned}
\]
The Mahalanobis distance can therefore be interpreted as the Euclidean
distance from the training mean after the covariance structure of the
training data has been normalized.

To assess how different the evaluation samples are from
the training distribution, we compute the empirical
95th percentile $D_{95}$ of the Mahalanobis distances
of the Region A training samples. For an evaluation set
$S$, we define
\begin{equation}
f_{95}(S)=\frac{1}{|S|}
\sum_{\mathbf{z}\in S}
\mathcal{I}\left[D_M(\mathbf{z})>D_{95}\right],
\end{equation}
where $\mathcal{I}$ is the indicator function.
Thus, $f_{95}$ represents the fraction of evaluation
samples whose Mahalanobis distance exceeds the
95th percentile of the training distances. A larger
value of $f_{95}$ indicates that more evaluation samples
lie farther from the training distribution than is
typically observed in the training set.
\end{appendix}

\begin{Backmatter}

\paragraph{Acknowledgments}
A.H. is deeply grateful to a dear friend, Maram Ammar (Mechanical Engineer, AUB), for all fruitful discussions and insights. The authors gratefully acknowledge the American University of Beirut (AUB) for providing the high-performance computing (HPC) resources used in this work. The AI coding assistant Claude Code (Anthropic), running the Claude Opus 5.5 model, was used to help translate the original data assimilation code from YAO (C) and MATLAB into Python and to clean and document the machine-learning code; all code was reviewed and validated by the authors, who take full responsibility for it.

\paragraph{Funding Statement}
This research was supported by the Lebanese American University (LAU) student employment fund (Fall 2024) and the Center for Advanced Mathematical Sciences (CAMS, AUB) fellowship. {The funders had no role in study design, data collection and analysis, decision to publish, or preparation of the manuscript.}

\paragraph{Competing Interests}
The authors declare none.

\paragraph{Data Availability Statement}
The velocity fields used in this study were obtained from the
Copernicus Marine Service. The satellite altimetry product
is available at \url{https://doi.org/10.48670/moi-00148}
\citep{CMEMS_altimetry},
and the Mediterranean Sea physics reanalysis is available
at \url{https://doi.org/10.48670/mds-00375} \citep{CMEMS_reanalysis}. The code used in this study, including the implementation of the variational data assimilation algorithm of \citet{issa2016modelling} and the scripts for training, cross-validating and evaluating the CNN, for the drifter release experiments and for the figures, is archived at \url{https://doi.org/10.5281/zenodo.24584649} \citep{hammoud2026code}. The gain-map datasets of Regions A and B and the trained models are available at \url{https://doi.org/10.5281/zenodo.24584829} \citep{hammoud2026data}.

\paragraph{Ethical Standards}
The research meets all ethical guidelines, including adherence to the legal requirements of the study country.

\paragraph{Author Contributions}
Conceptualization: J.B.; L.I. Methodology: A.H.; J.B.; L.I. Software: A.H. Validation: A.H.; J.B.; L.I. Visualization: A.H. {Writing -- original draft: A.H; J.B; L.I.} Writing -- review and editing: A.H.; J.B.; L.I. Project administration: J.B.; L.I. Supervision: J.B.; L.I. Funding acquisition: L.I. {All authors approved the final submitted draft.}

\printbibliography

\end{Backmatter}

\end{document}